# Magnetic structure and multiscale structural characterization of $EuPd_2Sn_4$

Alberto Martinelli,*[,a] Clemens Ritter [b], Imen Trabelsi [c,d], Rached Ben Hassen [d], Ivan Čurlík [e], Julián Sereni [f], Giorgio Palla [c], Riccardo Freccero [c] and Mauro Giovannini [a,c]

[a.] *CNR-SPIN Corso Perrone 24, I-16152 Genova, Italy.*
[b.] *Institut Laue - Langevin, 71 Avenue des Martyrs, 38042 Grenoble Cedex 9 – France.*
[c.] *Dipartimento di Chimica e Chimica Industriale, University of Genova, Via Dodecaneso 31, I-16146 Genova, Italy*
[d.] *Laboratory of Materials and Environment for Sustainable Development LR18ES10, University of Tunis El Manar, Tunisia.*
[e.] *Faculty of Humanities and Natural Sciences, University of Prešov, 17.novembra 1, Prešov, Slovakia*
[f.] *Department of Physics, CAB-CNEA, CONICET, 8400 San Carlos de Bariloche, Argentina*

$EuPd_2Sn_4$ is an intermetallic compound in which localized Eu magnetism is associated with a cage-like Pd–Sn framework. Here, its structural and magnetic properties are investigated over multiple length scales by combining synchrotron X-ray diffraction, pair distribution function analysis, neutron powder diffraction, and first-principles calculations. The average orthorhombic *Pnma* structure is retained down to low temperature, with no evidence of a structural phase transition. However, the diffraction data reveal pronounced anomalous Eu displacements, consistent with short-range anisotropic dynamics and *suggesting a distinct displacement behaviour of the Eu substructure* from the Pd–Sn framework. Neutron diffraction reveals a commensurate non-collinear antiferromagnetic structure described by a commensurate propagation vector $\mathbf{k} = [0,0,½]$. First-principles calculations support a predominantly divalent and localized $Eu^{2+}$ state with highly localized $4f$ states within a metallic Pd–Sn framework. The coexistence of localized Eu magnetism, anomalous low-frequency Eu dynamics, and a relatively rigid metallic Pd–Sn framework identifies $EuPd_2Sn_4$ as an interesting intermetallic system for investigating the interplay between magnetic order and structural dynamics.

## Introduction

In the course of our systematic investigation of the Eu-Pd-Sn ternary system, several intermetallic compounds have been reported, including, EuPdSn,[1,2] $EuPdSn_2$,[3,4,5] $EuPd_2Sn_4$,[6] $Eu_2Pd_2Sn$,[7,8] $Eu_3Pd_4Sn_{13}$.[9] Europium can, in principle, adopt a trivalent state ($Eu^{3+}$ with electronic configuration $4f^6$), which corresponds to a Van Vleck ion with a nonmagnetic $J = 0$ ground state and low-lying thermally accessible excited states that may contribute to temperature-dependent paramagnetism. However, in the compounds belonging to this ternary system (as in most intermetallic compounds[10]) europium is predominantly stabilized in the divalent state ($Eu^{2+}$ with electronic configuration $4f^7$), which carries a large localized magnetic moment. For $Eu^{2+}$, the Hund’s rules ground state is characterized by $S = 7/2$ and $L = 0$, leading to $J = 7/2$. Because the orbital angular momentum is quenched ($L = 0$), crystal electric field (CEF) effects are expected to be negligible to first order. Neutron diffraction studies[2,4,8] often reveal complex magnetic behaviour in Eu–Pd–Sn compounds, including anisotropic magnetic ordering, multiple magnetic phase transitions, and nontrivial field–temperature phase diagrams.

In particular, $EuPd_2Sn_4$ exhibits an antiferromagnetic ordering of Eu atoms at $T_N$ ~11 K, with an effective magnetic moment ($\mu_{eff}$) of 7.95 $\mu_B$/Eu atom, in excellent agreement with the expected value for $Eu^{2+}$ ($S=7/2$, $L=0$ and $J=7/2$) and a field-induced transition toward a ferromagnetic-like state possibly due to a non-collinear ordering of magnetic moments in the antiferromagnetic state.[6] A metamagnetic regime separates these phases, indicating competing magnetic interactions and a delicate balance between different magnetic ground states.

The isotypic $EuAu_2In_4$ compound is characterized by predominantly antiferromagnetic interactions.[11] It exhibits weak antiferromagnetic ordering at $T_N$ ~ 8.5 K with a small negative Curie–Weiss temperature and an almost linear, nonsaturating field dependence, indicating weak exchange coupling. In contrast, $EuPd_2Sn_4$ shows stronger competing interactions, with a positive Curie–Weiss temperature ($\theta_{cw}$ = +4.98 K), despite antiferromagnetic ordering below $T_N$ ~11 K. This behavior indicates a significant contribution from ferromagnetic exchange interactions. Furthermore, the field-induced metamagnetic transition and the evolution toward a ferromagnetic-like state suggest a delicate balance between different magnetic configurations. These features motivated us to undertake a more detailed investigation of the complex magnetic behaviour of $EuPd_2Sn_4$.

In this study, a comprehensive analysis of the structural and magnetic properties of $EuPd_2Sn_4$ is carried out across different length scales using synchrotron X-ray elastic scattering techniques, including X-ray powder diffraction and pair distribution function analysis. The magnetic structure is determined by neutron diffraction, revealing a non-collinear antiferromagnetic structure, with a complex spin arrangement. Therefore, the present neutron diffraction results provide direct experimental evidence for the hypothesis of non-collinear magnetic order.[6] These experimental results are complemented by *ab-initio* calculations.

## Experimental

Samples were prepared using stoichiometric amounts of pure elements (Eu 99.99 mass % and Sn 99.999 mass % by Smart Elements, Vienna - Austria; Pd 99.5 mass % from Chimet, Arezzo - Italy) weighed in a glove box and enclosed in tantalum crucibles sealed by arc welding under pure argon atmosphere. The reactant mixture was melted by using an induction furnace under a stream of pure argon and then annealed in a resistance furnace at 600 °C for two weeks. Finally, the sample was quenched in cold water.

Elastic X-ray scattering analysis (X-ray powder diffraction: XRPD; pair distribution function analysis: PDF) was carried out at the high-intensity – high-resolution ID22 beamline[12,13] of the European Synchrotron Radiation Facility (ESRF) (Grenoble, France), using a wavelength $\lambda$ = 0. 24826 Å.

XRPD data were collected in the temperature range 4 – 290 K. A reference pattern from $LaB_6$ powder (NIST 660a) was acquired to evaluate the instrumental line broadening. Rietveld refinements were carried out using the Thompson–Cox–Hastings pseudo-Voigt function convoluted with an axial divergence asymmetry correction. Peak broadening was modelled by combining an isotropic Lorentzian strain contribution with anisotropic strain broadening within the Stephens model. In the final cycle, the following parameters were refined: the scale factor; the zero point of the detector; the background; the unit cell parameters; the atomic site coordinates not constrained by symmetry; the atomic displacement parameters; the anisotropic microstrain broadening using the parameters described in ref.[14] tracing back to the approach presented in ref [15].

For PDF analysis, data were collected at 4 K and 290 K; moreover, scattering from an empty borosilicate capillary was measured. Total scattering data reduction to obtain $G(r)$, the reduced PDF, and $S(Q)$, the total-scattering structure function, was achieved using the PDFgetX3 software[16] with $Q_{max}$ = 14.6 $Å^{-1}$. Structural modelling of the $G(r)$ function was carried out using the PDFgui software;[17] the parameters obtained from the Rietveld refinements were used for the starting structural models. In the last cycle of the fitting the following parameters were refined: the scale factor; the structural parameters; the atomic positions not constrained by symmetry; the anisotropic atomic displacement parameters according to the space group symmetry; the dynamic correlation factor. The parameters describing the experimental resolution effects ($Q_{\text{damp}}$ and $Q_{\text{broad}}$) were determined using the standard $LaB_6$ sample.

Neutron powder diffraction (NPD) was performed at the Institut Laue Langevin (ILL) (Grenoble, France) using the high-intensity D20 diffractometer. NPD patterns were collected using the high resolution 90° take-off angle configuration and a wavelength $\lambda$ = 1.5420 Å in the temperature range 1.5 – 15 K.[18] Data with higher statistics were collected at 15 K (in the paramagnetic state) and at the base temperature 1.5 K (below the magnetic transition temperature). To minimize the effect of the strong neutron absorption of natural Eu ($\sigma_{\text{abs}}$ = 4530 b), a large-area sample holder with flat-plate geometry was used;[19] for this purpose, powdered $EuPd_2Sn_4$ was dispersed and fixed in the single-crystal silicon flat-wafer sample holder with an alcoholic solution (ethanol) of GE varnish. Besides the normal protocol, Rietveld refinement for the magnetic structure was carried out by fitting the difference pattern obtained by subtracting the pattern collected at 15 K in the paramagnetic state, from data collected at 1.5 K (well below the magnetic ordering transition temperature). The resulting difference patterns consists of purely magnetic Bragg peaks. Representation analysis for determining the allowed magnetic symmetries was carried using the program Basireps,[20] whereas compatible magnetic space groups were checked using MaxMagn.[21]

All density functional theory (DFT) calculations were performed with the plane wave pseudopotential code Quantum ESPRESSO (v.7.5)[22,23,24] at the DFT+$U$ level of theory using the PBE exchange-correlation functional. The *Eu.paw.z_17.atompaw.wentzcovitch.v1.2.upf* pseudopotential was taken from the SSSP PBE Efficiency v2.0 library,[25,26,27] while *Pd.pbe-n-kjpaw_psl.1.0.0.UPF* and *Sn.pbe-dn-kjpaw_psl.1.0.0.UPF* were taken from the PSlibrary.[29,28] A $3 \times 10 \times 6$ $k$-point mesh and an 80/480 Ry kinetic-energy cutoff for wavefunctions and charge density, respectively, were adopted on the basis of total-energy convergence tests (Figure S1). A Gaussian smearing of 0.01 Ry was employed. The Hubbard $U$ correction of 6 eV was applied to the Eu 4*f* states. Such a value was chosen depending on the shift of the localized 4*f* states with respect to the Fermi level as a function of the $U$ value (Figure S2) and based on literature data for Eu-containing intermetallics.[30,31] The SCF electronic convergence threshold was set to $10^{-8}$ Ry; the ionic relaxation was considered converged with total-energy changes less than $10^{-5}$ Ry and all components of the residual atomic forces were smaller than $10^{-4}$ Ry/Bohr. Variable-cell geometry optimizations were performed at different pressures (0, 1, 3, 6, 9, 12, 15, 20, 25, 30 GPa), imposing an antiferromagnetic (AFM) ordering by splitting the Eu 4*c* Wyckoff position into two symmetry-inequivalent sites enabling the assignment of opposite spin orientations. Electronic structure calculations were performed on a $1 \times 1 \times 2$ supercell in order to simulate an AFM ground state closer to the one derived from neutron diffraction experiments. Due to the high computational cost, the supercell was constructed from the unit cell relaxed at zero pressure, without performing a further geometry optimization. Projected density of states and Löwdin charges were calculated with the projwfc.x program.

## Results and discussion

### X-ray powder diffraction and pair distribution function analysis

Rietveld refinements confirm that $EuPd_2Sn_4$ crystallizes in the orthorhombic system (space group *Pnma*; n° 62) and retains the $NdRh_2Sn_4$-type structure over the entire investigated temperature range (4 – 290 K; Figure 1). Faint peaks corresponding to one or more unidentified phases are observed in the XRPD pattern. Structural data at 290 K and 4 K are listed in Table 1.

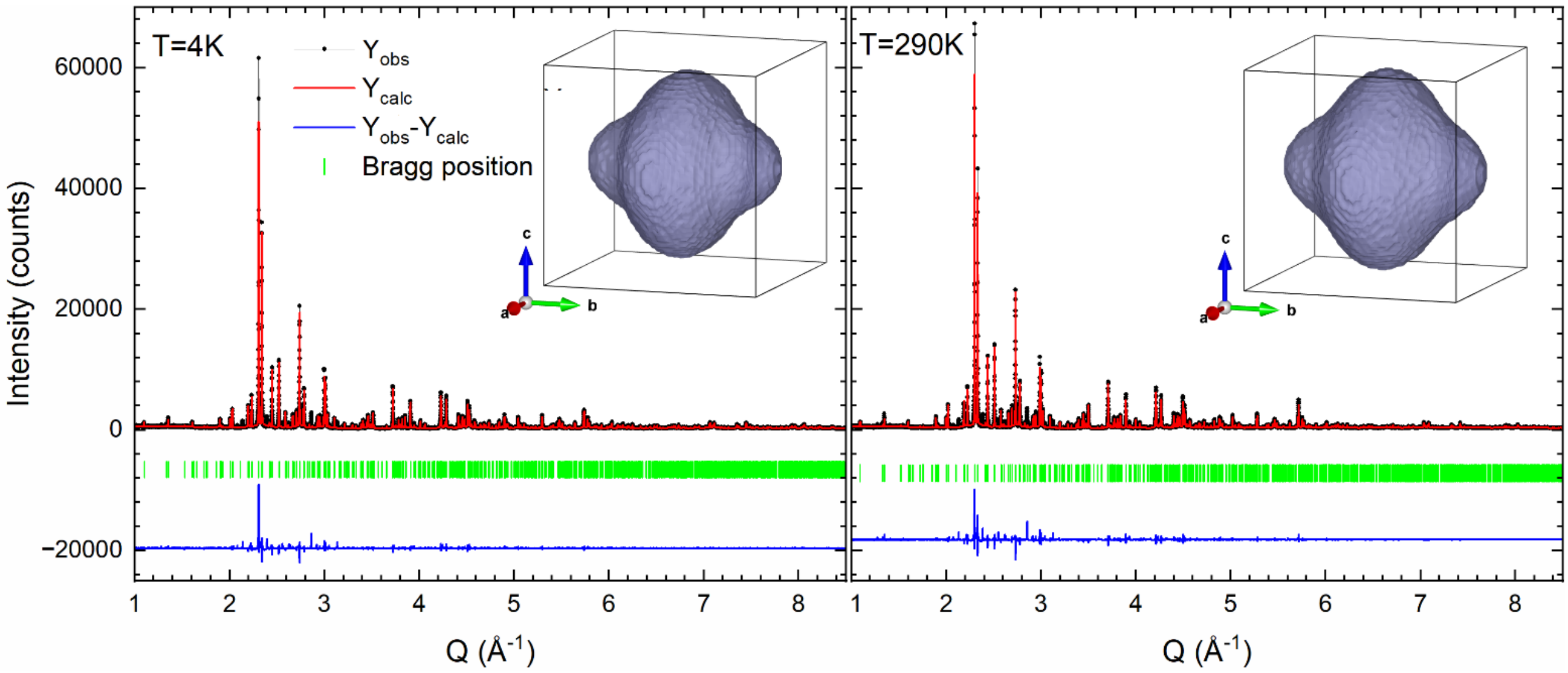

Figure 1 Rietveld refinement plot for $EuPd_2Sn_4$ (synchrotron XRPD data collected at 4 K, on the left, and 290 K, on the right); the inset shows the tensor surfaces representing the direction dependence of the microstrain broadening at 4 K and 290 K.

Table 1 Structural data of $EuPd_2Sn_4$ at 290 K (upper data) and 4 K (lower data) obtained by Rietveld refinement (synchrotron XRPD data); space group type *Pnma* (n° 62).

| **Lattice parameters (Å)** | | |
| --- | --- | --- |
| *a* | *b* | *c* |
| 18.6535(1)<br>18.5660(1) | 4.6009(1)<br>4.5867(1) | 7.2827(1)<br>7.2607(1) |

| **Atomic positions** | | | | |
| --- | --- | --- | --- | --- |
| Atom | Wyckoff site | *x* | *y* | *z* |
| Eu | 4*c* | 0.3576(1)<br>0.3574(1) | ¼ | 0.0147(1)<br>0.0142(1) |
| Pd(1) | 4*c* | 0.0351(1)<br>0.0345(1) | ¼ | 0.7448(1)<br>0.7454(1) |
| Pd(2) | 4*c* | 0.2871(1)<br>0.2870(1) | ¼ | 0.5314(1)<br>0.5312(1) |
| Sn(1) | 4*c* | 0.1813(1)<br>0.1819(1) | ¼ | 0.8170(1)<br>0.8165(1) |
| Sn(2) | 4*c* | 0.1936(1)<br>0.1937(1) | ¼ | 0.2334(1)<br>0.2330(1) |
| Sn(3) | 4*c* | 0.0328(1)<br>0.0329(1) | ¼ | 0.3618(1)<br>0.3626(1) |
| Sn(4) | 4*c* | 0.4333(1)<br>0.4335(1) | ¼ | 0.4847(1)<br>0.4818(1) |

| **Agreement factors (%)** | | | |
| --- | --- | --- | --- |
| $R_{\text{F-factor}}$ | 4.07<br>6.56 | $R_{\text{Bragg}}$ | 6.79<br>3.50 |

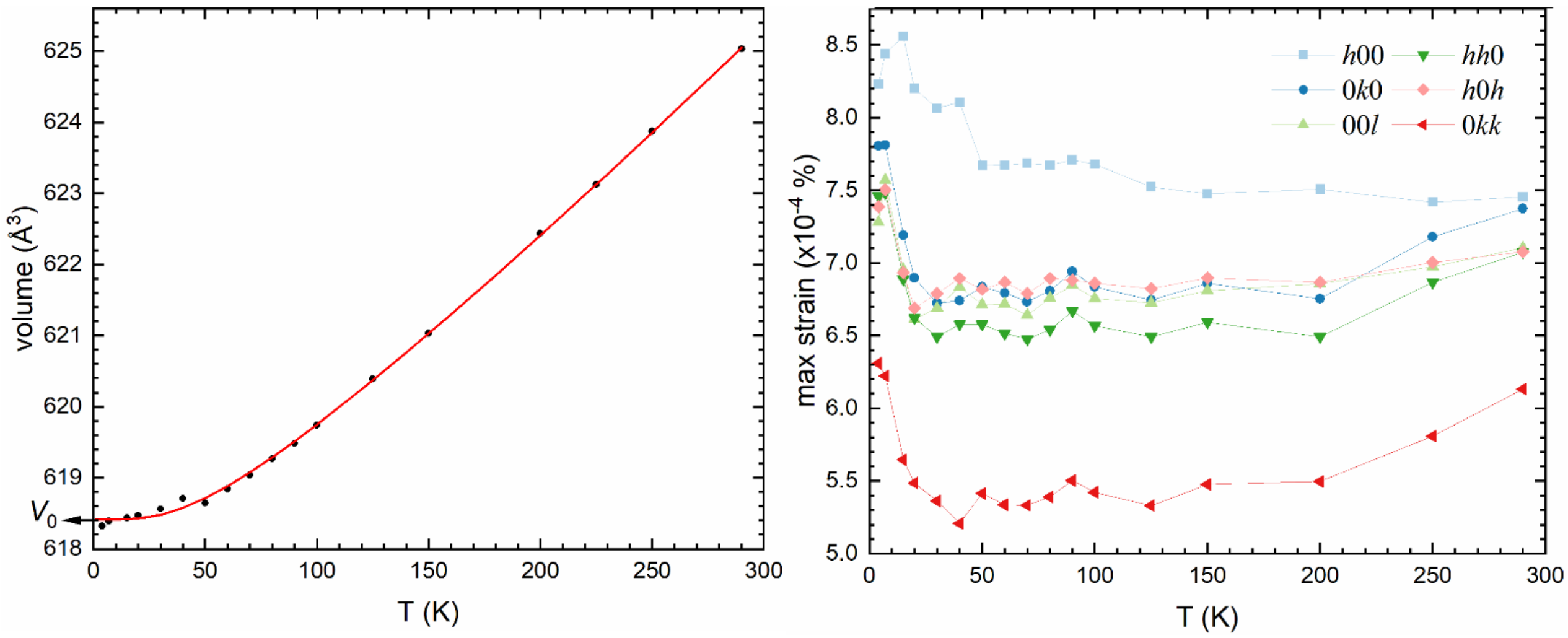

Figure 2 Temperature dependence of the unit cell volume (on the left; the solid line represents the best fit to a 2nd order Grüneisen approximation) and of the microstructural strain along the representative crystallographic directions (on the right; the error bars are smaller than the symbol size).

The thermal expansion behaviour of $EuPd_2Sn_4$ was investigated by fitting the unit cell volume over the temperature range 4 – 290 K. A $2^{nd}$ order Grüneisen approximation for the equation of state at zero-pressure:[32]

$$V(T) = \frac{V_0 U}{Q - bU} + V_0 \qquad \text{Eq. 1}$$

Where $Q = V_0 K_0/\gamma'$ and $b = (K_0' - 1)/2$. In this expression, $\gamma'$ is the dimensionless Grüneisen parameter (of the order of unity); $K_0$ is the bulk modulus, $K_0'$ its derivative with respect to pressure; $V_0$ is the zero-temperature limit of the unit cell volume; $U$ is the internal energy per unit cell, which calculated by the Debye approximation:

$$U(T) = 9Nk_BT\left(\frac{T}{\Theta_D}\right)^3 \int_0^{\frac{T}{\Theta_D}} \frac{x^3 dx}{e^x - 1} \qquad \text{Eq. 2}$$

Where $N$ is the number of atoms in the unit cell; $k_B$ is the Boltzmann constant; $\Theta_D$ is the Debye temperature and $T$ is the temperature. The fit was carried out assuming $K_0$ = 84.9 GPa and $K_0'$ = 2.9 (arb. units) as obtained by computational analysis (see §3.3) and $\Theta_D$ = 180 K, whereas $\gamma'$ was treated as free parameter. In particular, $\Theta_D$ was evaluated by fitting low-temperature specific heat data.[6] Notably, a satisfactory fit requires the use of two Debye contributions: the first associated with the heavier Eu atoms, yielding $\Theta_{D(\mathrm{Eu})}$= 115 K, and the second corresponding to the remaining six atoms (2 Pd and 4 Sn), with $\Theta_{D(\mathrm{Pd,Sn})}$= 225 K. This behaviour suggests partially decoupled vibrational modes between the Eu substructure and the Pd–Sn framework. Given the nonlinear dependence of the vibrational energy and related thermodynamic functions on $\Theta_D$, an effective value was estimated using a weighting scheme based on $\Theta_D^{-3}$. This yields an effective Debye temperature of approximately ~ 180 K. The Grüneisen approximation successfully accounts for the observed temperature dependence of the cell volume, with only a slight deviation observed below ~10 K, likely due to magnetostriction (Figure 2, on the left).

A noticeable increase in microstrain across all crystallographic directions is observed below ~20 K, with a maximum reached at around 10 K, close to the magnetic transition temperature. Figure 2, on the right, shows temperature dependence of the maximum apparent strain (max-strain), estimated from the diffraction peak width for the selected (*hkl*) reflections. The increase in microstrain in the temperature range of the magnetic transition is consistent with a magnetoelastic contribution to the crystal structure thermal dependence. These values are calculated by FullProf from the refined anisotropic peak-broadening parameters within the Stephens formalism[33] and provide a measure of the reflection-dependent microstrain broadening. The increase in microstrain across the magnetic transition suggests an additional contribution associated with magnetoelastic coupling, whereby the onset of magnetic order affects the local distribution of interplanar spacings through magnetostrictive effects. The development or rearrangement of magnetic domains could also contribute to the observed broadening, through the associated spatially heterogeneous strain fields. However, the present diffraction data do not allow us to distinguish between these possible contributions. The tensor surfaces at 4 K and 290 K show similar overall shapes and exhibit some degree of anisotropy (insets in Figure 1), but no drastic change is observed with temperature. This feature, as well as the similar temperature dependence of the microstrain parameters on temperature, indicates that structural distortions in the crystal symmetry can be excluded.

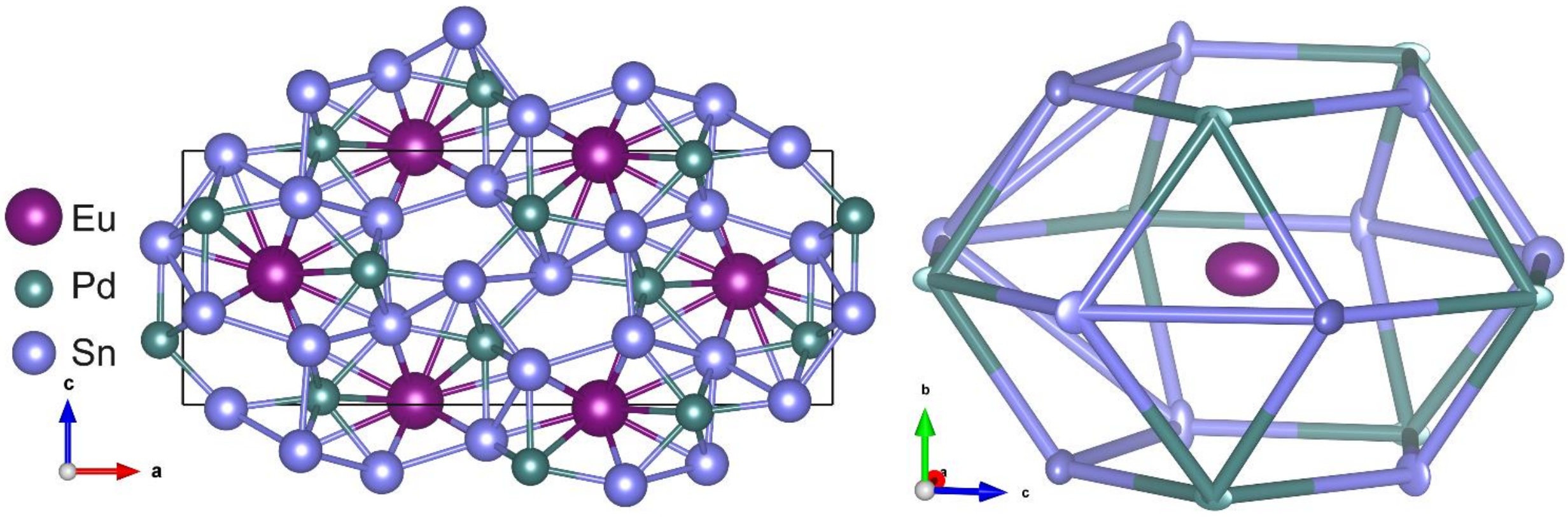

Figure 3 On the left: Crystal structure of $EuPd_2Sn_4$. On the right: Coordination (pseudo-Frank-Kasper) polyhedron around Eu with atoms represented as 90% probability displacement ellipsoids.

The crystal structure of $EuPd_2Sn_4$ (Figure 3, on the left) is isotypic with that observed in $NaAu_2Ga_4$ and $REAu_2In_4$ compounds, which has been described as constituted of Au-Ga/In channels encapsulating the Na/*RE* elements.[34,35] Eu atoms are found in a 3-dimensional pseudo-Frank-Kasper environment constituted of 7 and 11 atoms of Pd and Sn, respectively; Figure 3 (on the right) depicts the Eu coordination environment with atoms represented as 90% probability displacement ellipsoids.

The temperature dependence of the isotropic atomic displacement parameters $B_{iso}$ reveals a marked dynamical contrast between the Eu atoms and the Pd/Sn framework (Figure 4). While the Pd and Sn sites display relatively small displacement parameters with only moderate thermal increase, consistent with conventional structural vibrations in a rigid metallic framework, the Eu site shows significantly larger $B_{iso}$ values throughout the investigated temperature range.

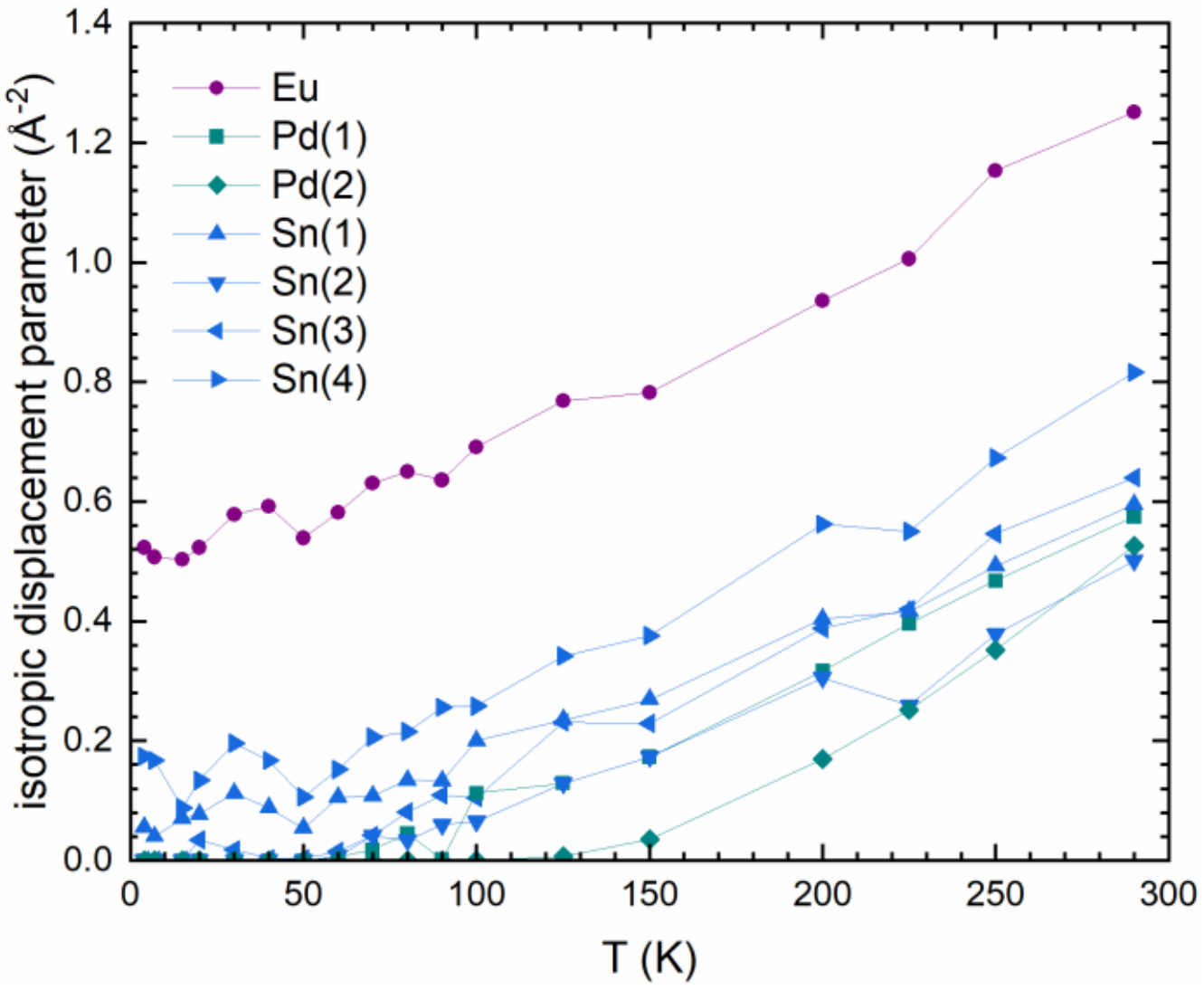

Figure 4 Thermal dependence of the isotropic displacement parameters ($B_{iso}$) for the different atoms constituting the $EuPd_2Sn_4$ crystal structure.

In particular, the Eu displacement parameters remain markedly enhanced even at low temperature, pointing to a substantially different displacement behaviour of the Eu substructure. Although the $B_{iso}$ values alone do not allow static and dynamic contributions to be distinguished, their magnitude and temperature dependence suggest enhanced Eu displacements compared with the relatively rigid Pd/Sn framework. Further insight into the vibrational behaviour is provided by the analysis of the specific-heat data. As mentioned before, a satisfactory description of the experimental data up to 300 K requires two Debye contributions, with significantly different characteristic temperatures: 115 K for the Eu substructure and 225 K for the Pd–Sn framework (comprising two Pd and four Sn atoms). These distinct Debye temperatures point to different characteristic vibrational energy scales for the two substructures, with the Eu-related contribution occurring at a lower energy scale. This result is consistent with a comparatively softer vibrational response of Eu with respect to the Pd–Sn framework.

The reduced PDF function, $G(r)$, was fitted over distinct distances ranges (local: 2-15 Å; medium: 20- 50 Å; local+medium range: 2-50 Å) to probe potential structural distortions and variations. The results show that the *Pnma* structural model at both 4 K and 290 K provides a satisfactory fit across all ranges (Figure 5), with no significant structural distortions observed at the local scale.

The structural parameters obtained from the PDF refinements are in full agreement with those determined by Rietveld refinement, indicating that the average orthorhombic structure provides a satisfactory description of the material. Refinements performed over long real-space distances (20–50 Å) are well described by the average orthorhombic *Pnma* structure and yield nearly isotropic Eu displacement parameters. Conversely, short-range PDF refinements (2–15 Å) reveal substantially enhanced anisotropic Eu displacements, indicating a distinct local displacement behaviour that is not captured by the average isotropic model.

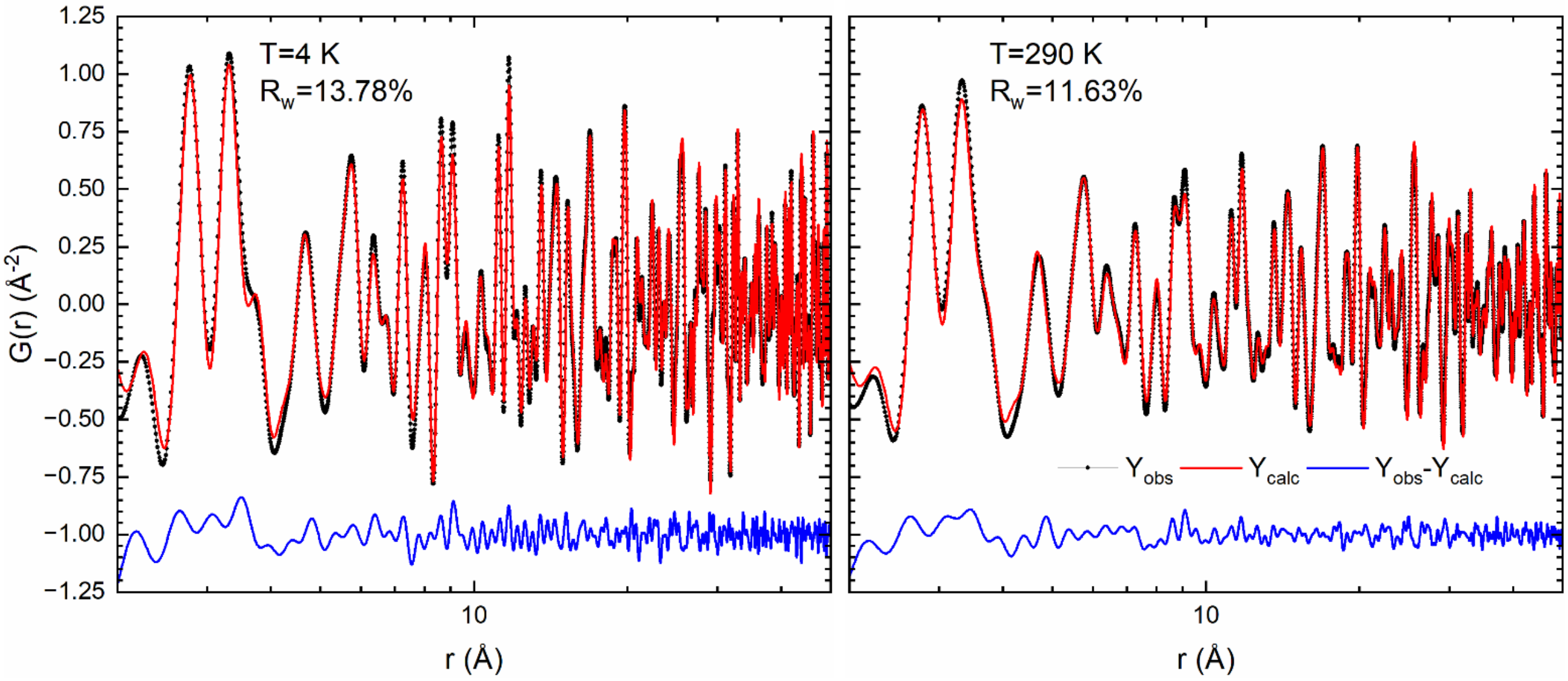

Figure 5 Experimental $G(r)$ functions of $EuPd_2Sn_4$, at 4 K (on the left) and 290 K (on the right), fitted using the *Pnma* structural model (data are plotted on a logarithmic distance scale to highlight the local region; the difference between the observed data and the fitting function is shown in the lower field).

In particular, the anisotropic displacement parameters refined from both Rietveld and PDF data reveal an elongation of the Eu displacement ellipsoid along the *c*-axis, which is enhanced upon cooling (Figure 3, on the right). These findings suggest that Eu experiences a strongly anisotropic local environment within the oversized Pd/Sn coordination polyhedron, while the average long-range *Pnma* symmetry remains preserved.

The enhanced Eu displacements observed in the structural refinements, together with the distinct vibrational energy scales inferred from the specific-heat analysis, point to a comparatively soft and anisotropic vibrational response of the Eu substructure. Taken together, these observations support a scenario of enhanced local Eu dynamics, possibly involving anharmonic vibrations with a rattling-like character. However, the available structural and thermodynamic data do not establish whether these vibrations correspond to genuinely localized low-frequency modes, nor do they allow static and dynamic contributions to the local displacements to be unambiguously separated. Direct information on the phonon spectrum would be required to confirm the existence and nature of such modes.

## Neutron diffraction and magnetic structure

Upon cooling, additional magnetic Bragg reflections appear in the NPD patterns, indicating the onset of long-range magnetic order (Figure 6). All magnetic reflections can be indexed using a commensurate propagation vector $\mathbf{k}$ = [0,0,½], corresponding to the *Z*-point in the Brillouin zone of the parent space group *Pnma*.

The symmetry-allowed magnetic moments orderings were calculated and tested applying the representation analysis of the magnetic structure. The corresponding little group $\mathbf{G_k}$ contains all 8 symmetry operations of the space group type *Pnma*. The irreducible representations (IR) of $\mathbf{G_k}$ for the 4*c* Wyckoff position (occupied by the magnetic Eu atom) are both 2-dimensional (Table 2), and the magnetic representation decomposes into IR as $\mathbb{Z}_m(4c) = 2mZ_1 \oplus 4mZ_2$. The Fourier coefficients of the allowed IR are indicated in Table 3.

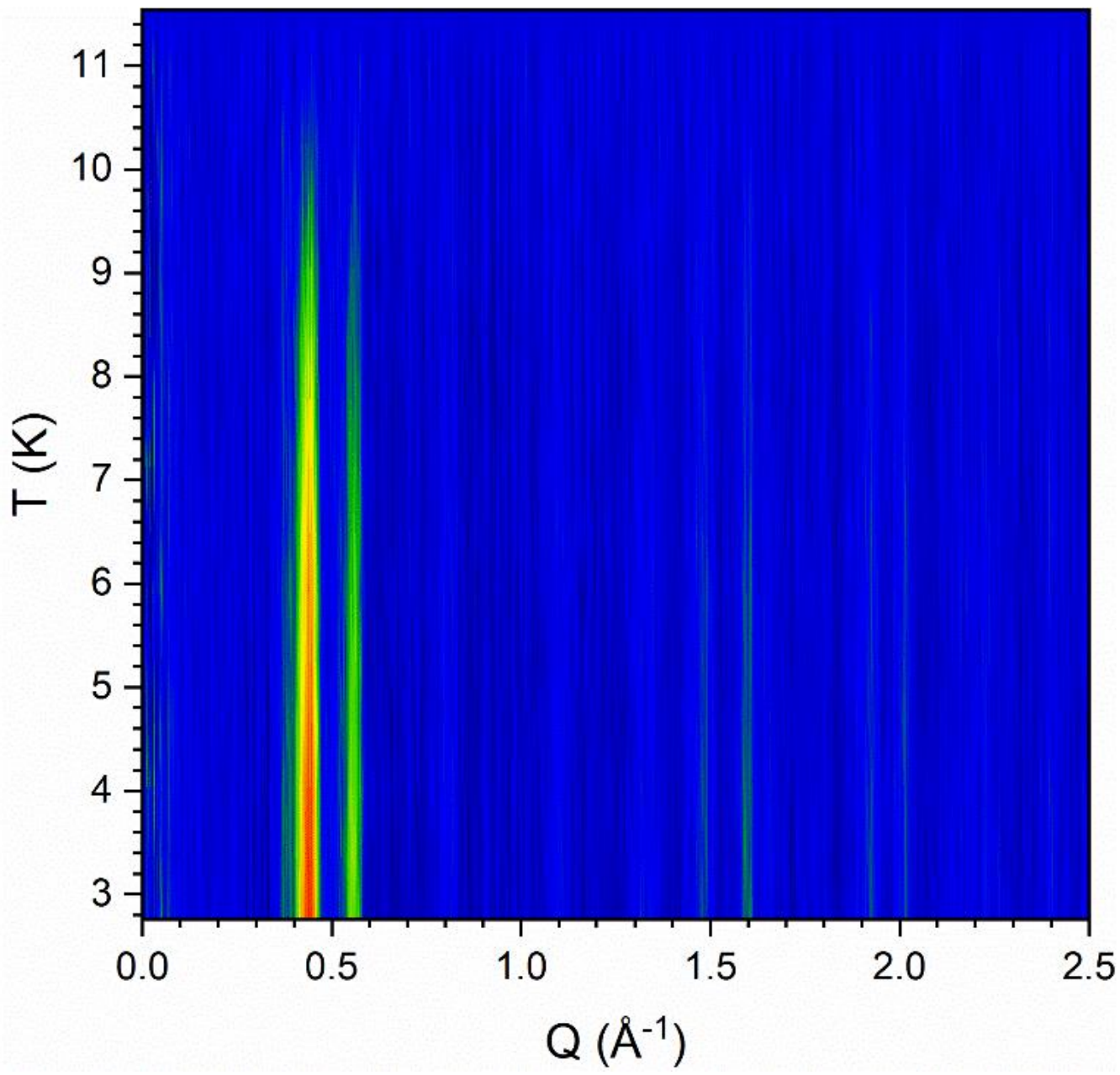

Figure 6 Temperature dependent evolution of the magnetic Bragg peaks in $EuPd_2Sn_4$ (NPD data obtained by subtracting the data collected at ~11 K from those collected below $T_N$).

Table 2 Small irreducible representations of the little group $\mathbf{G_k}$.

| **IR** | **symmetry operations** | | | | | | | | | | | | | | | |
|---|---|---|---|---|---|---|---|---|---|---|---|---|---|---|---|---|
| | $1$ | | $2$ (½,0,0)<br>$x$, ¼, ¼ | | $2$ (0,½,0)<br>$0, y, 0$ | | $2$ (0,0,½)<br>¼, $0, z$ | | $\bar{1}$<br>0,0,0 | | $n$ (0,½,½)<br>¼, $y, z$ | | $m$<br>$x$, ¼, $z$ | | $a$<br>$x, y$, ¼ | |
| $mZ_1$ | 1 | 0 | 0 | $\bar{1}$ | $\bar{1}$ | 0 | 0 | $\bar{1}$ | $\bar{1}$ | 0 | 0 | $\bar{1}$ | 1 | 0 | 0 | $\bar{1}$ |
| | 0 | 1 | $\bar{1}$ | 0 | 0 | 1 | 1 | 0 | 0 | 1 | 1 | 0 | 0 | 1 | $\bar{1}$ | 0 |
| $mZ_2$ | 1 | 0 | 0 | $\bar{1}$ | $\bar{1}$ | 0 | 0 | $\bar{1}$ | 1 | 0 | 0 | 1 | $\bar{1}$ | 0 | 0 | 1 |
| | 0 | 1 | $\bar{1}$ | 0 | 0 | 1 | 1 | 0 | 0 | $\bar{1}$ | $\bar{1}$ | 0 | 0 | $\bar{1}$ | 1 | 0 |

Table 3 Fourier coefficients (of the allowed IR) obtained from the basis vectors for the 4*c* site (atomic positions of Eu atoms); *a*, *b*, *p*, *q*, *r*, *u*, *v*, and *w* represent the free parameters of the allowed magnetic structures.

| **Coordinates** | | | **Irreducible representations (IR)** | | | | | |
|---|---|---|---|---|---|---|---|---|
| | | | $mZ_1$ | | | $mZ_2$ | | |
| *x* | ¼ | *z* | 0 | *u+p* | 0 | *u+a* | 0 | *v+b* |
| *x*+½ | ¼ | -*z*+½ | 0 | *v+w* | 0 | *-w-q* | 0 | *p+r* |
| - *x* | ¾ | -*z* | 0 | *-u+p* | 0 | *u-a* | 0 | *v-b* |
| -*x*+½ | ¾ | *z*+½ | 0 | *v-w* | 0 | *w-q* | 0 | *-p+r* |

Symmetry-allowed magnetic configurations associated with these IRs, and consistent with one of the allowed maximal magnetic space subgroups (Figure 7), were tested against the NPD data.

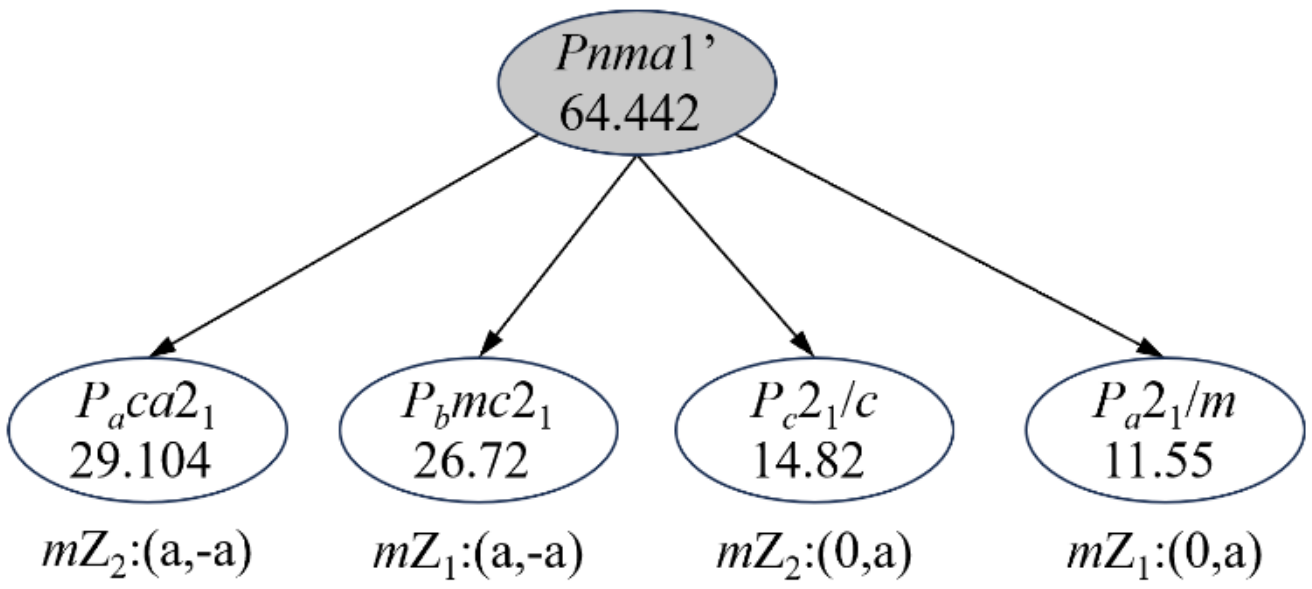

Figure 7 Maximal subgroups of *Pnma*.1’ for a propagation vector **k** = [0,0,½] allowing a non-zero magnetic moment at Wyckoff position 4*c* occupied by Eu atoms; the corresponding IRs are indicated with their order parameter; magnetic space group type are indicated in the Belov-Neronova-Smirnova (BNS) notation.

Due to the strong neutron absorption of Eu, which substantially reduces the coherent scattering intensity, the magnetic structure refinement was performed using a combined Rietveld approach. The refinement was carried out by simultaneously fitting the full diffraction pattern collected at 1.5 K and the magnetic difference pattern obtained by subtracting the 15 K data (in the paramagnetic phase) from the 1.5 K data. Both datasets were refined within a single least-squares cycle in FullProf, with their respective scale factors constrained to maintain a fixed proportionality, ensuring a consistent intensity normalization between nuclear and magnetic scattering contributions. This procedure improves the stability of the refinement in the presence of strong absorption effects and enhances the sensitivity to the weak magnetic scattering signal.

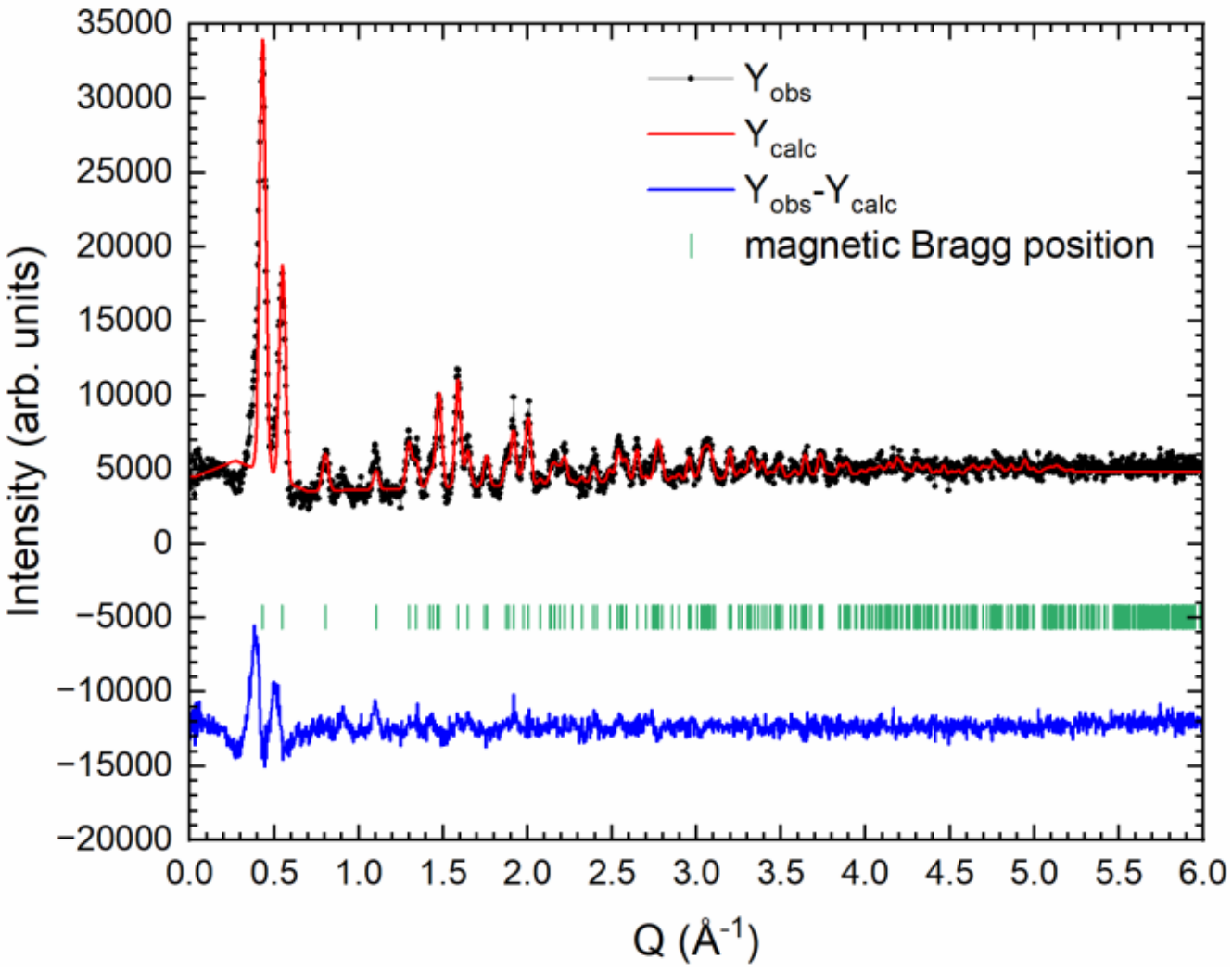

Figure 8 Rietveld refinement plots obtained using a NPD difference pattern where only magnetic Bragg peaks are present ($R_{mag}$ = 16.5 %).

A satisfactory description of the observed magnetic intensities is provided by combining different Fourier coefficients allowed by the IR $mZ_2$. In particular, the eight Fourier coefficients allowed by the representation analysis for the IR $mZ_2$ (Table 3) were examined according to the symmetry constraints of the candidate magnetic space groups (**Errore. L'origine riferimento non è stata trovata.**). Thus, the refined magnetic structure is not obtained from an arbitrary choice of some Fourier coefficients, but their selection is constrained by the magnetic symmetry rather than by the quality of the diffraction fit alone. In this way, a combination of only four Fourier coefficients was found to generate a magnetic configuration that provides a good description of the experimental magnetic Bragg reflections. The resulting Rietveld refinement (Figure 8) yields a non-collinear antiferromagnetic structure, with Eu moments confined to the *ac* plane and antiferromagnetically stacked along the *c*-axis (Figure 9).

Table 4 Description of the magnetic structure of $EuPd_2Sn_4$ at 4 K **(**magnetic space group $P_aca2_1/P_{2b}m'c'2_1$ in the Belov-Neronova-Smirnova /new unified notation)**.**

| | | | | | |
|---|---|---|---|---|---|
| Parent space group (number) | *Pnma* (n° 62) | | | | |
| Transformation from parent basis to magnetic structure unit cell | (**a**, **b**, 2**c**; 0, 0, 0) | | | | |
| Propagation vector | **k** = [0,0,½] | | | | |
| Magnetic space group type symbol (number) | $P_aca2_1$ (n° 29.104) (BNS) - $P_{2b}m'c'2_1$ (26.10.177) (UNI) | | | | |
| Transformation to standard setting of the magnetic space group | (-**c**, **b**, **a**; 0, ¼, ⅛) | | | | |
| Magnetic point group (number) | *mm*21’ (7.2.21) | | | | |
| Magnetic unit cell parameters (Å) | 18.5660(1) 4.5867(1) 14.5214(1) | | | | |
| Magnetic space group symmetry operations ($1^{st}$ column) and centring operations ($2^{nd}$ column) | *x*, *y*, *z*, +1 | *x*, *y*, *z*, +1 | | | |
| | *x*, -*y*+½, *z*, -1 | *x*, *y*, *z*+½, -1 | | | |
| | *x*+½, *y*, -*z*+¼, -1 | | | | |
| | *x*+½, -*y*+½, -*z*+¼, +1 | | | | |
| Positions of magnetic atoms | Eu1 | 0.3574(1) | ¼ | 0.0071(1) | |
| | Eu2 | 0.1426(1) | ¾ | 0.2571(1) | |
| Positions of non-magnetic atoms | Pd1 | 0.0345(1) | ¼ | 0.3727(1) | |
| | Pd2 | 0.4655(1) | ¾ | 0.6227(1) | |
| | Pd3 | 0.2870(1) | ¼ | 0.2656(1) | |
| | Pd4 | 0.2129(1) | ¾ | 0.5156(1) | |
| | Sn1 | 0.1819(1) | ¼ | 0.4082(1) | |
| | Sn2 | 03181(1) | ¾ | 0.6582(1) | |
| | Sn3 | 0.1937(1) | ¼ | 0.1165(1) | |
| | Sn4 | 0.3063(1) | ¾ | 0.3665(1) | |
| | Sn5 | 0.0329(1) | ¼ | 0.0904(1) | |
| | Sn6 | 0.4671(1) | ¾ | 0.3405(1) | |
| | Sn7 | 0.4335(1) | ¼ | 0.1212(1) | |
| | Sn8 | 0.0665(1) | ¾ | 0.3712(1) | |

| | | | | | | |
|---|---|---|---|---|---|---|
| Magnetic atoms, moment components ($m_x$, $m_y$, $m_z$), symmetry constraints and moment amplitude ($\lvert M\rvert$ in $\mu_B$) | Eu1 | 6.16(9) | 0 | -1.6(1) | $m_x$,0, $m_z$ | 6.37(9) |
| | Eu2 | 6.16(9) | 0 | -1.6(1) | $m_x$,0, $m_z$ | 6.37(9) |
| Primary IR and order parameter | $mZ_2$:(a,-a) (four-dimensional) | | | | | |

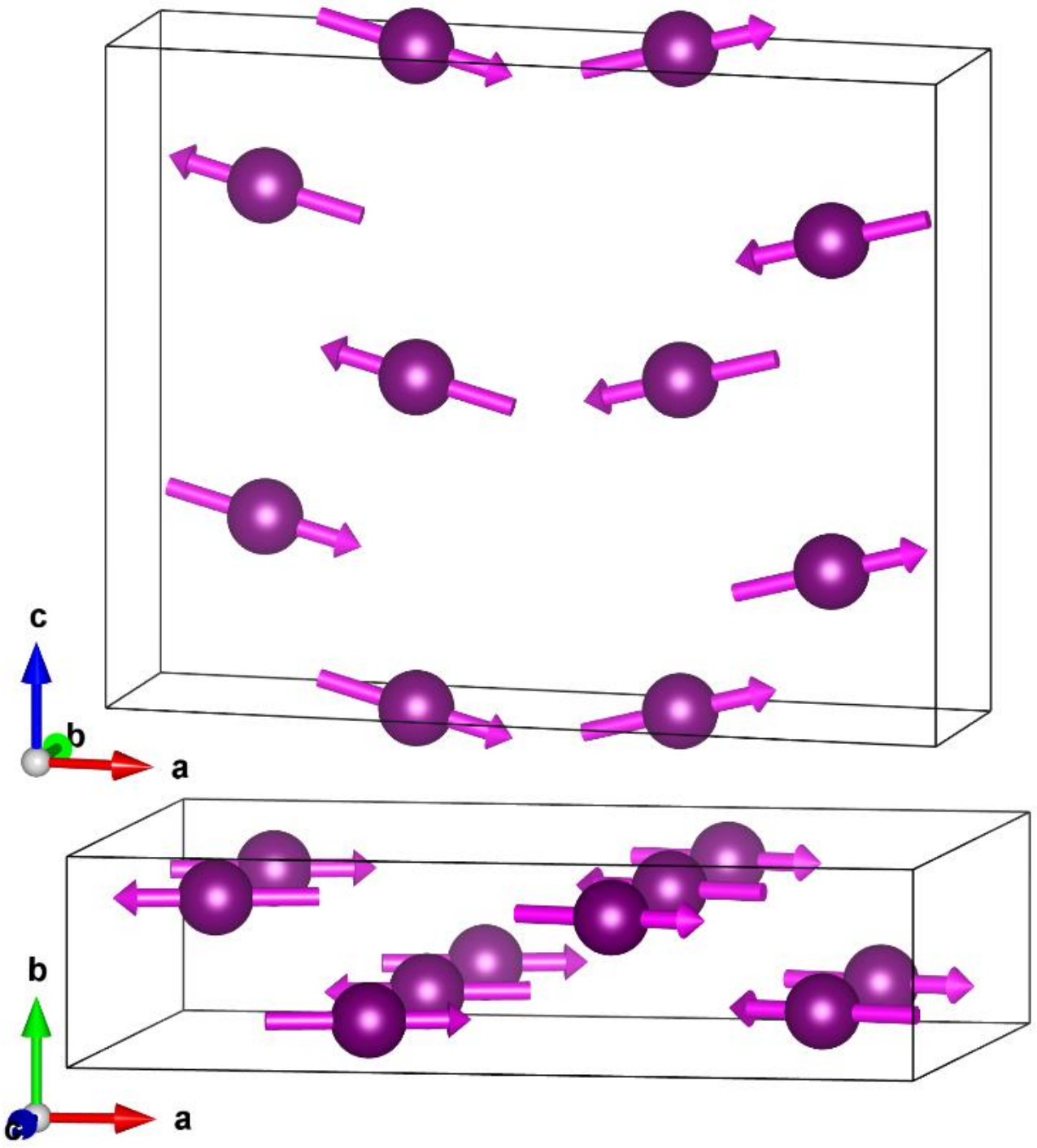

Figure 9 Representation of the antiferromagnetic ordering of the Eu magnetic moments in $EuPd_2Sn_4$ viewed along two different crystallographic directions.

The magnetic moment results 6.37(9) $\mu_B$, slightly lower than the $Eu^{2+}$ spin-only saturation value of 7.0 $\mu_B$ ($\mu_{sat} = gJ$). The magnetic structure fulfils the symmetry of the magnetic space group $P_aca2_1/P_{2b}m'c'2_1$ in the Belov-Neronova-Smirnova (BNS)/new unified (UNI) notation (Table 4).

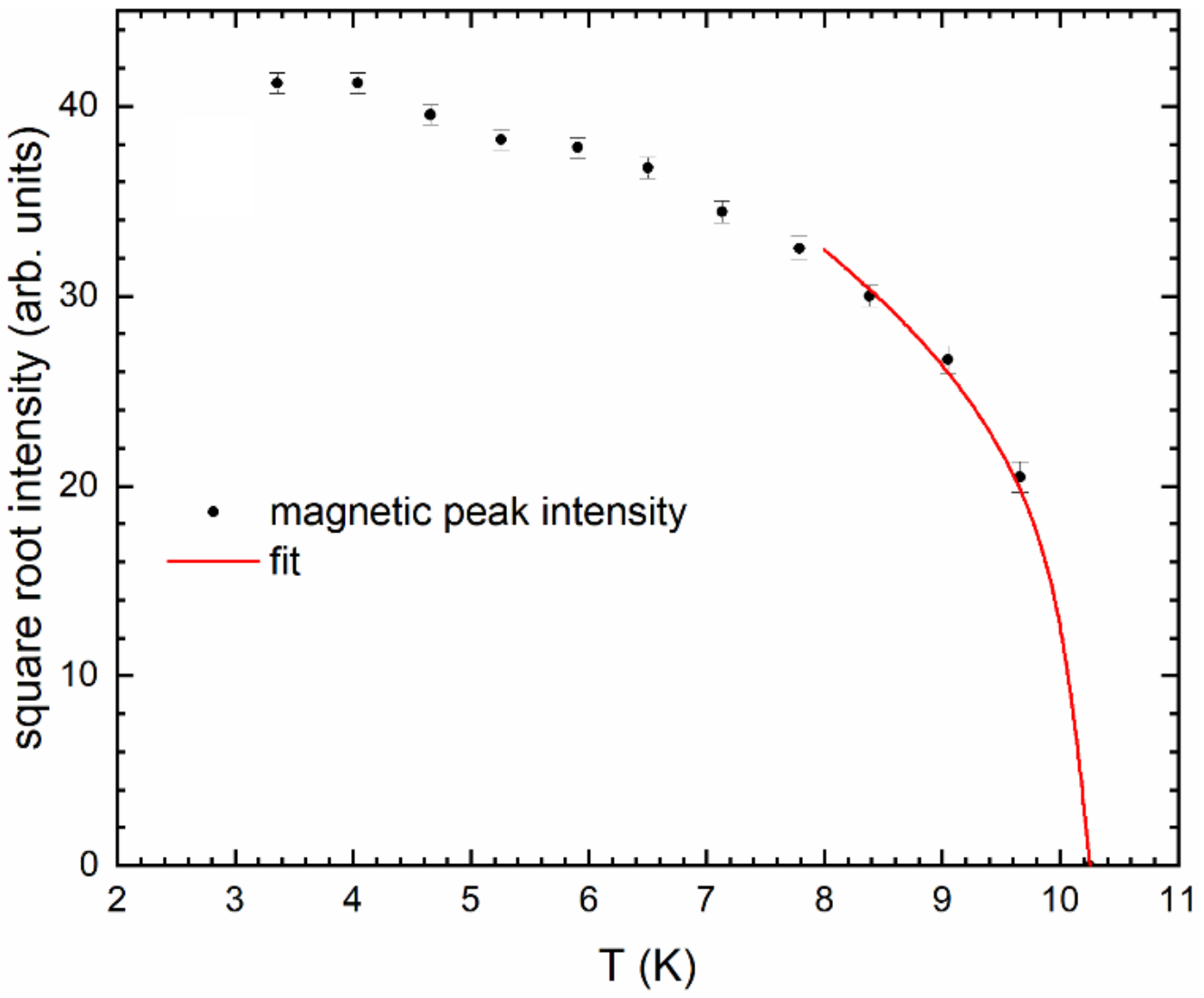

Figure 10 Temperature dependence of the magnetic peak intensity (NPD fast scan data); the continuous line represents a power law fitting with $\beta \sim 0.343$.

Fast scan NPD data were fitted for determining the dependence of the ordered magnetic moment on $T$, a quantity that is linearly correlated to the order parameter of the magnetic transition. The magnetic order parameter extracted from neutron diffraction follows a power-law behavior $\sqrt{I} = A(T_m - T)^\beta$, yielding a critical exponent $\beta = 0.343$ and magnetic transition temperature $T_N = 10.25$ K (Figure 10), in fair agreement with value obtained by magnetization and specific heat measurements.[6] The value of $\beta$ is consistent with a three-dimensional XY-type transition. This agrees with the observed magnetic structure, where the ordered moments are confined to the *ac* plane.

The observed non-collinear magnetic arrangement may be considered in the context of competing exchange interactions between the $Eu^{2+}$ moments. As discussed in our previous study,[6] the positive Curie–Weiss temperature, despite the occurrence of antiferromagnetic ordering, together with the field-induced metamagnetic transition, points to the coexistence of ferromagnetic and antiferromagnetic exchange contributions. Their competition may contribute to stabilizing the non-collinear magnetic configuration observed here. However, the present NPD results establish the magnetic arrangement, but do not allow the individual exchange interactions or their relative contributions to be determined.

## Equation of State and Electronic Structure

A third-order Birch–Murnaghan EoS[36] fit to the energy–volume data (Figure S3) yielded a bulk modulus $K_0$ = 84.9 GPa, an equilibrium volume $V_0$ = 655.81 $Å^3$, and $K'_0$ = 2.9. Fits using alternative EoS formulations (Murnaghan[37], Birch[38] and Vinet[36]) are reported in Table S1 and show good agreement, confirming the robustness of the extracted parameters. The difference between the calculated $V_0$ and the experimental one (Figure 2, on the left) may be partially attributed to the known tendency of the PBE functional to overestimate equilibrium lattice volumes,[39] an effect that can be further enhanced by the Hubbard-$U$ treatment of localized Eu $4f$ states.[40]

The AFM ground state was confirmed by the obtained total magnetization of 0.00 $\mu_B$/cell. The spin magnetic moments turned out to be essentially localized on the Eu atoms, with calculated values of 7.10 $\mu_B$, resulting from *s*, *p*, *d* and *f* contributions of 0.02, 0.02, 0.16 and 6.90, respectively. The population of the $4f$ states, given by the sum of spin-up and spin-down occupations, is 7.14, therefore supporting the presence of divalent Eu.

In line with these findings, the calculated density of states (DOS) and projected density of states (PDOS) (Figure 11) shows sharp and narrow peaks at about −1.8 eV associated with Eu $4f$ states. The reduced bandwidth of these peaks supports the localized nature of the $4f$ levels. The metallic character of $EuPd_2Sn_4$ is confirmed by a finite DOS at $E_F$. The region from about –11 to –6 eV is mainly contributed by the Sn $5s$ states, while the Sn-$5p$ display a significant energetic overlap with Pd states in the range from about –5 eV to $E_F$, particularly with Pd-$4d$ from about −5 to −3 eV, hinting at the covalent nature of Sn–Pd bonds (Figure 11 c and d).

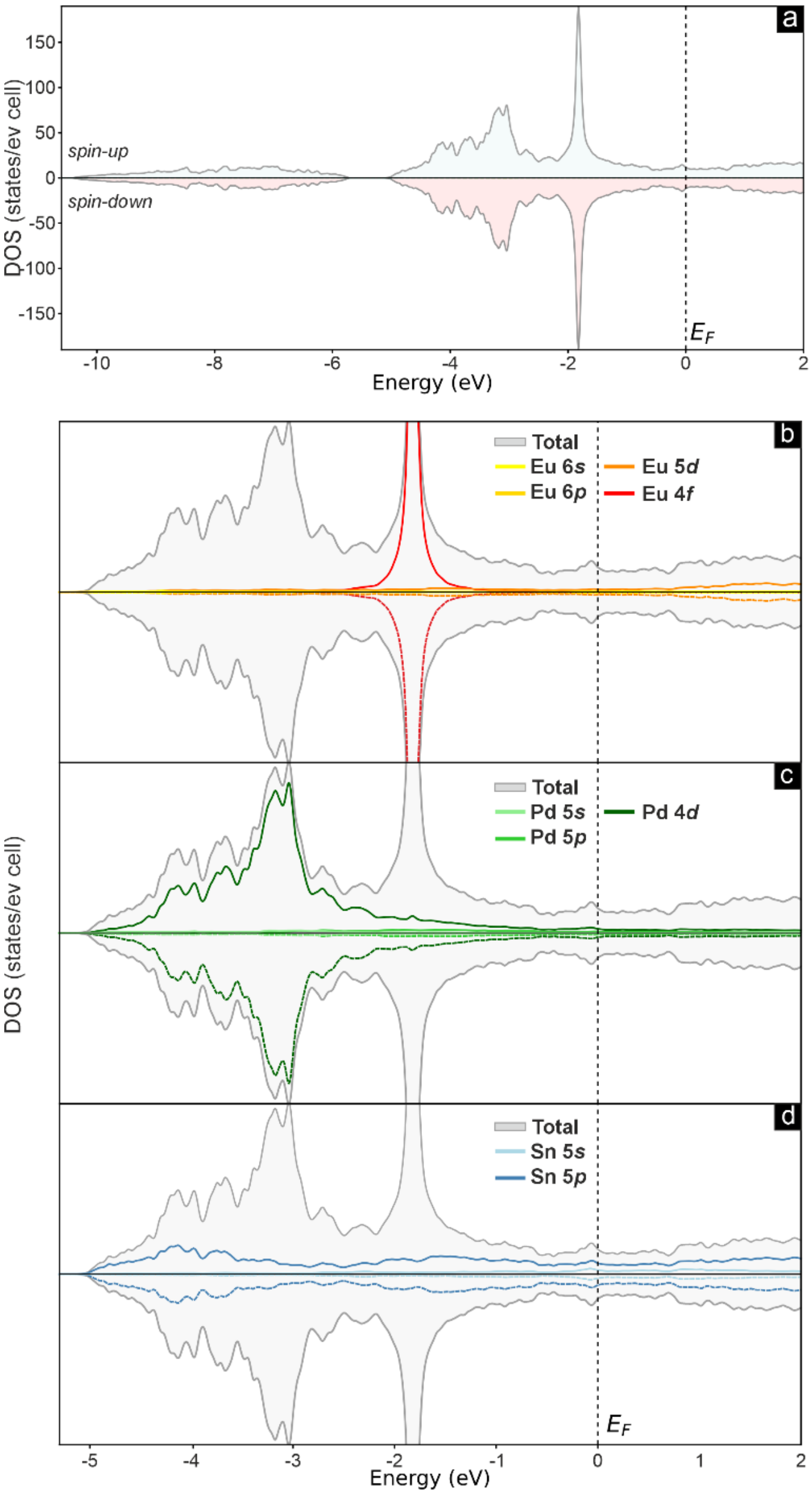

Figure 11 Electronic density of states of $EuPd_2Sn_4$ with AFM order: (a) total DOS and orbital-projected density of states (PDOS) for (b) Eu, (c) Pd, and (d) Sn atoms.

Moreover, the fact that Pd-*d* levels are filled and spread over a quite wide energy range suggests a palladium charge acceptor behavior and further supports its active involvement in chemical bonding. It is worth noting that the DOS and PDOS of $EuPd_2Sn_4$ show interesting analogies with those of other palladium-containing rare-earth tetrelides.[4,41,42] The calculated average Löwdin charges (Eu +0.08, Pd −0.96, Sn +0.46; charge spilling 0.16%) indicate that the charge transfer takes place primarily from Sn to Pd. Negatively charged transition metals in intermetallic compounds have been reported with increasing frequency in recent years, mostly from electron-density-derived charges.[43,44,45,46] $EuPd_2Sn_4$ therefore provides an interesting example in which the anionic character of Pd is inferred from wave-function-derived charges. The nearly zero Löwdin charge on the Eu atoms, a feature already reported for rare-earth elements,[47] may be considered indicative of its active involvement in chemical bonding. The nature of such interactions and a more detailed chemical bonding description of $EuPd_2Sn_4$ will be addressed in future investigations.

The electronic structure results provide a useful framework for discussing the possible origin of the magnetic ordering observed experimentally. In particular, the coexistence of localized $Eu^{2+}$ $4f^7$ moments and a metallic electronic structure makes indirect exchange interactions mediated by conduction electrons, such as RKKY-type interactions, a plausible mechanism for coupling the Eu moments. Furthermore, the experimentally observed non-collinear antiferromagnetic arrangement may arise from competition among exchange interactions associated with different Eu–Eu interaction pathways. Such competing interactions could favour a complex magnetic configuration over a simple collinear antiferromagnetic arrangement. However, the present calculations do not allow these mechanisms to be distinguished or quantified, as they do not include a systematic evaluation of the exchange coupling parameters or a comparison of the energies of different non-collinear magnetic configurations.

## Conclusions

A comprehensive investigation of the structural, magnetic, and electronic properties of $EuPd_2Sn_4$ was carried out by combining synchrotron X-ray powder diffraction, pair distribution function analysis, neutron powder diffraction, and density-functional-theory calculations. Synchrotron X-ray diffraction demonstrates that the compound retains the orthorhombic *Pnma* structure over the entire investigated temperature range from 4 to 290 K, with no evidence of a structural phase transition. The temperature dependence of the unit-cell volume is satisfactorily described within a Grüneisen framework, while the pronounced increase in microstrain below approximately 20 K, with a maximum close to the magnetic ordering temperature, provides evidence for a magnetostrictive response associated with the onset of magnetic order. The structural analysis also reveals an unusual dynamical behavior of the Eu substructure. Compared with the relatively rigid Pd–Sn framework, Eu exhibits anomalously large atomic displacement parameters, already at low temperature. Pair distribution function shows that this anisotropic behavior is particularly evident at short length scales, whereas the long-range structure remains well described by the average *Pnma* model. The Debye analysis of the specific-heat data provides further indications of a distinct vibrational behaviour of the Eu substructure with respect to the Pd–Sn framework. In particular, the two contributions yield significantly different Debye temperatures (115 K for Eu and 225 K for the Pd–Sn framework), suggesting partially decoupled vibrational dynamics and a lower characteristic energy scale for Eu-related vibrations. This observation, combined with the anomalously large and anisotropic Eu atomic displacement parameters and the pseudo-Frank–Kasper coordination environment, supports a scenario of enhanced local Eu dynamics with a possible rattling-like character. However, the available structural and thermodynamic data do not allow to unambiguously support this scenario, which would require a direct characterization of the phonon spectrum for confirmation.

Neutron diffraction reveals long-range antiferromagnetic order below approximately 10 K with a commensurate propagation vector $\mathbf{k}$ = [0,0,½]. The magnetic structure is non-collinear magnetic structure, with a refined ordered moment of 6.37(9) $\mu_B$, and is described by the magnetic space group $P_aca2_1$. The *ab-initio* calculations support a predominantly divalent Eu state with strongly localized 4*f* electrons. At the same time, a finite density of states at the Fermi level confirms the metallic character of the compound, while the electronic structure indicates substantial interaction between Pd and Sn states and a predominantly covalent contribution to the Pd–Sn bonding.

Overall, the results demonstrate that $EuPd_2Sn_4$ is characterized by a remarkable coexistence of long-range structural stability, local anharmonic Eu dynamics, magnetoelastic effects, and complex non-collinear antiferromagnetic order. This combination makes the compound a promising model system for studying the interplay between localized magnetic moments, lattice dynamics, and electronic structure in cage-like intermetallic materials. The low-frequency Eu vibrational modes and their coupling to the magnetic and structural degrees of freedom also motivate further investigations of the thermal-transport and magnetoelastic properties of this compound.

# References

1 D. T. Adroja, S. K. Malik, Phys. Rev. B 1992 **45** 779

2 P. Lemoine, J.M. Cadogan, D.H. Ryan, M. Giovannini, J. Phys. Condens. Matter 2012 **24** 236004

3 I. Čurlik, M. Giovannini, F. Gastaldo, A. M. Strydom, M. Reiffers, J. G. Sereni, J. Phys. Condens. Matter 2018 **30** 495802

4 A Martinelli, D Ryan, J Sereni, C Ritter, A Leineweber, I Čurlík, R Freccero, M Giovannini, J. Mater. Chem. C 2023 **11** 7641

5 J. Sereni, I. Čurlik I., A. Martinelli, M. Giovannini, Phys. Rev. B 2025 **111** 174403

6 I Čurlík, M Zapotoková, F. Gastaldo, M. Reiffers, J. G. Sereni, M. Giovannini, Phys. Status Solidi B 2021 **258** 2000633

7 M. Giovannini, I. Čurlík, R. Freccero, P. Solokha, M. Reiffers, J. Sereni, Inorg. Chem. 2021 **60** 8085

8 A. Martinelli, D. H. Ryan, J. G. Sereni, C. Ritter, I. Čurlík, M. Giovannini, Phys. Rev. B 2024 **109** 104424

9 I. Trabelsi, I. Čurlík, A. Martinelli, J. Sereni, R. Ben Hassen, M. Giovannini; IEEE Transactions on Magnetics 2026 **62** 6400104

10 S. Engel, E. C. J. Gießelmann, R. Pöttgen. O. Janka, Rev Inorg Chem **43** 2023 571

11 S. Sarkar, M. J. Gutmann, S. C. Peter, Cryst. Growth Des. 2013 **13** 42854

12 A. Fitch, C. Dejoie, E. Covacci, G. Confalonieri, O. Grendal, L. Claustre, P. Guillou, J. Kieffer, W. de Nolf, S. Petitdemange, M. Ruata, Y. Watiera, J Synchr. Radiation 2023 **30** 1003

13 A. Martinelli, Proposal HC-5820: "The Crystal Structure of EuPd2Sn4 in the Magnetic State"; DOI: 10.15151/ESRF-ES-1922857859

14 J. Rodriguez-Carvajal, T. Roisnel, Mater. Sci. Forum 2004 **443–444** 123–126

15 Rodriguez-Carvajal, J., Fernandez-Diaz, M. T. & Martinez, J. L., J. Phys. Condens. Matter 1991 **3** 32154

16 P. Juhás, T. Davis, C.L. Farrow, S.J.L. Billinge, J. Appl. Crystallogr. 2013 **46** 560

17 C.L. Farrow, P. Juhas, J.W. Liu, D. Bryndin, E.S. Božin, J. Bloch, T. Proffen, S.J.L. Billinge, J. Phys. Condens. Matter. 2007 **19** 335219

18 A. Martinelli, M. Brando, C. Ritter, Institut Laue-Langevin (ILL) doi:10.5291/ILL-DATA.5-31-3075

19 M. Potter, H. Fritzsche, D. H. Ryan, L. M. D. Cranswick, J. Appl. Cryst. 2007 **40** 489

20 C. Ritter, 2011 **170**, 263

21 J.M. Perez-Mato, S.V. Gallego, E.S. Tasci, L. Elcoro, G. de la Flor, M.I. Aroyo, Annu. Rev. Mater. Res. 2015, **45** 13.1

22 P. Giannozzi, S. Baroni, N. Bonini, M. Calandra, R. Car, C. Cavazzoni, D. Ceresoli, G. L. Chiarotti, M. Cococcioni, I. Dabo, A. Dal Corso, S. de Gironcoli, S. Fabris, G. Fratesi, R. Gebauer, U. Gerstmann, C. Gougoussis, A. Kokalj, M. Lazzeri, L. Martin-Samos, N. Marzari, F. Mauri, R. Mazzarello, S. Paolini, A. Pasquarello, L. Paulatto, C. Sbraccia, S. Scandolo, G. Sclauzero, A. P. Seitsonen, A. Smogunov, P. Umari, R. M. Wentzcovitch, J. Phys. Condens. Matter 2009 **21** 395502

23 P. Giannozzi, O. Andreussi, T. Brumme, O. Bunau, M. Buongiorno Nardelli, M. Calandra, R. Car, C. Cavazzoni, D. Ceresoli, M. Cococcioni, N. Colonna, I. Carnimeo, A. Dal Corso, S. de Gironcoli, P. Delugas, R. A. DiStasio Jr, A. Ferretti, A. Floris, G. Fratesi, G. Fugallo, R. Gebauer, U. Gerstmann, F. Giustino, T. Gorni, J. Jia, M. Kawamura, H.-Y. Ko, A. Kokalj, E. Küçükbenli, M. Lazzeri, M. Marsili, N. Marzari, F. Mauri, N. L. Nguyen, H.-V. Nguyen, A. Otero-de-la-Roza, L. Paulatto, S. Poncé, D. Rocca, R. Sabatini, B. Santra, M. Schlipf, A. P. Seitsonen, A. Smogunov, I. Timrov, T. Thonhauser, P. Umari, N. Vast, X. Wu, S. Baroni, J. Phys. Condens. Matter 2017 **29** 465901

24 P. Giannozzi, O. Baseggio, P. Bonfà, D. Brunato, R. Car, I. Carnimeo, C. Cavazzoni, S. de Gironcoli, P. Delugas, F. Ferrari Ruffino, A. Ferretti, N. Marzari, I. Timrov, A. Urru, S. Baroni, J. Chem. Phys. 2020 **152** 154105

25 G. Prandini, A. Marrazzo, I. E. Castelli, N. Mounet, N. Marzari, npj Comput. Mater. 2018 **4** 72

26 J. Yu et al., in preparation

27 SSSP app: https://sssp.materialscloud.org

28 A. Dal Corso, Comput. Mater. Sci. 2014 **95** 337

29 Quantum ESPRESSO pseudopotentials library. https://pseudopotentials.quantum-espresso.org/legacy_tables/ps-library (last accessed 16/07/2026)

30 A. K. Singh, D. P. Panda, S. Mehta, A. Mondal, S. C. Peter, Phys. Rev. B 2022 **106** 224414

31 J. Shuai, H. Geng, Y. Lan, Z. Zhu, C. Wang, Z. Liu, J. Bao, C.-W. Chu, J. Sui, Z. Ren, Proc. Natl. Acad. Sci. U.S.A. 2016 **113** E4125

32 L. Vočadlo, K. S. Knight, G. D. Price, I. G. Wood, Phys. Chem. Miner. 2002 **29** 132

33 P. W. Stephens, J. Appl. Cryst. 1999, **32** 281

34 V. Smetana, G. J. Miller, J. D. Corbett, Intermetallics, Inorg. Chem. 2013 **52** 12502

35 J. R. Salvador, K. Hoang, S. D. Mahanti, M. G. Kanatzidis, Inorganic Chemistry 2007 **46** 6933

36 M. Hebbache, M. Zemzemi, Phys. Rev. B 2004 **70** 224107

37 C. L. Fu, K. M. Ho, Phys. Rev. B 1983 **28** 5480

38 M. J. Mehl, B. M. Klein, D. A. Papaconstantopoulos, First-Principles Calculation of Elastic Properties, in: J. H. Westbrook, R. L. Fleischer (Eds.), Intermetallic Compounds: Principles and Practice, Vol. I: Principles, John Wiley & Sons, Chichester, UK, 1995, pp. 195–210

39 J. P. Perdew, A. Ruzsinszky, G. I. Csonka, O. A. Vydrov, G. E. Scuseria, L. A. Constantin, X. Zhou and K. Burke, Phys. Rev. Lett., 2008 **100** 136406

40 M. Shafiq, I. Ahmad and S. J. Asadabadi, J. Appl. Phys., 2014 **116** 103905

41 R. Freccero, L. C. Pereira, P. Solokha, S. De Negri, Inorg. Chem. 2023 **62** 1988

42 R. Freccero, P. Solokha, S. De Negri, J. Alloys Compd. 2024 **995** 174757

43 Yu. Grin, M. Armbrüster, A. Baranov, K. Finzel, M. Kohout, A. Ormeci, H. Rosner, F. R. Wagner, Phys. 2016 **114** 1250

44 L. Agnarelli, Y. Prots, M. Schmidt, M. Krnel, E. Svanidze, U. Burkhardt, A. Leithe-Jasper, Yu. Grin, ChemistryOpen 2022 **11** e202200118

45 A. Amon, E. Svanidze, A. Ormeci, M. König, D. Kasinathan, D. Takegami, Y. Prots, Y.-F. Liao, K.-D. Tsuei, L. H. Tjeng, A. Leithe-Jasper, Yu. Grin, Angew. Chem. Int. Ed. 2019 **58** 15928

46 R. Freccero, E. Spennati, G. Garbarino, P. Riani, Appl. Catal. B Environ. 2024 **343** 123532

47 G. Palla, L. S. Reitz, R. Freccero, S. De Negri, R. Dronskowski, Inorg. Chem. 2025 64 21067